\documentclass[11pt,a4paper]{article}

\usepackage[utf8]{inputenc}
\usepackage[T1]{fontenc}
\usepackage{mathpazo}
\usepackage[margin=2.2cm]{geometry}
\usepackage{amsmath,amssymb}
\usepackage{graphicx}
\usepackage{booktabs}
\usepackage{tabularx}
\usepackage{multirow}
\usepackage{float}
\usepackage{microtype}
\usepackage[numbers,sort&compress]{natbib}
\usepackage[colorlinks=true, linkcolor=blue, citecolor=blue, urlcolor=blue]{hyperref}

\newcolumntype{L}{>{\raggedright\arraybackslash}X}
\newcolumntype{C}{>{\centering\arraybackslash}X}

\title{\textbf{Proposal of a Method for Improving the Spatial Resolution of Large-Area Scintillation Detectors with Four-Channel SiPM Readout}}

\author{
    Yuri A. Kulchitsky$^{1,2,}$\thanks{Corresponding author: \texttt{Iouri.Koultchitski@cern.ch}, \texttt{kulchitsky@jinr.ru}} \quad and \quad
    Andrey N. Shalyugin$^{1}$\\[6pt]
    \small $^{1}$ \textit{Joint Institute for Nuclear Research, 141980 Dubna, Moscow Region, Russia}\\
    \small $^{2}$ \textit{B. I. Stepanov Institute of Physics of the National Academy of Sciences of Belarus, 220072 Minsk, Belarus}
}

\date{December 18, 2026}

\begin{document}
% =========================================================================

\maketitle

\begin{abstract}
\noindent This paper formulates and substantiates a methodological proposal for improving the spatial resolution of large-area plastic scintillation counters (illustrated by a full-scale prototype measuring $100 \times 45\text{ cm}^2$) to a conservative baseline better than $6\text{ cm}$ ($\sigma < 6\text{ cm}$) using four-channel peripheral readout with silicon photomultipliers (SiPMs). Baseline hit localization relies on analyzing logarithmic amplitude ratios and relative signal asymmetry across all four plate edges, decoupling coordinate estimation from deposited energy and suppressing light-collection fluctuations. Formulating the readout as an overdetermined two-dimensional inverse problem using Poisson maximum-likelihood estimation (MLE) reduces the uncertainty at the detector center by $15\text{--}20\,\%$ (down to $\sigma_x \approx 4.0\text{ cm}$ and $\sigma_y \approx 1.9\text{ cm}$), improves linearity, and defines a sequential optimization roadmap down to $\sigma_x \sim 2.2\text{--}2.5\text{ cm}$ and $\sigma_y \sim 1.1\text{--}1.3\text{ cm}$. Replacing vacuum PMTs with solid-state SiPMs combined with glueless edge light collection across a $\sim 1\text{ mm}$ air gap ensures immunity to magnetic fields, simplifies the mechanical design, and yields a $7.7\text{--}10.0$-fold gain in anode radiant sensitivity ($8.6$-fold at the $422\text{ nm}$ emission peak). A staged laboratory validation program using $^{241}\text{Am}$, $^{22}\text{Na}$, and $^{60}\text{Co}$ sources is also presented for prospective installations at the NICA, CEPC, and FCC-ee colliders as well as astroparticle detectors. Such large-area scintillation detectors are also in demand for solar physics and solar--terrestrial relations (``space weather'' monitoring), as well as for studying interactions of ultra-high-energy cosmic rays with the Earth's atmosphere within the framework of the developing ATHLET program.

\vspace{0.5em}
\end{abstract}

%========================================================
% 1
%========================================================
\section{Introduction}
\label{sec:introduction}
%========================================================

Advancements in detector instrumentation---encompassing the synthesis of new scintillating and optical media, the engineering of finely segmented tracking and calorimetric systems, and the refinement of readout and data processing techniques---play a decisive role in driving modern experimental high-energy, nuclear, and astroparticle physics forward~\cite{PDG2024, Grupen2008}.

Among established radiation detection techniques, plastic scintillation counters remain indispensable due to their sub-nanosecond timing capabilities, radiation tolerance, ease of fabrication, and economic viability when instrumenting large active areas \cite{Birks1964, Knoll2010, Akimov2006, Abramov1985}. Nevertheless, the operating conditions of upcoming experimental facilities---defined by extreme event rates, strong magnetic fields, and tight spatial envelopes---demand a fundamental modernization of conventional scintillation detectors. A central aspect of this evolution is the shift from vacuum photomultipliers to solid-state silicon photomultipliers (SiPMs), paired with novel algorithms for spatial event localization \cite{Buzhan2003, Dolgoshein2006, Acerbi2019}.

This research is directly driven by the instrumentation requirements for large-acceptance veto systems, muon identification stations, time-of-flight walls, and trigger hodoscopes across major operational and future collider complexes. Notable examples include the NICA facility (\textit{Nuclotron-based Ion Collider Facility}, specifically the MPD and SPD experiments) \cite{NICA2016, MPD2022, SPD2024}, the Large Hadron Collider detectors both in their current form and under the High-Luminosity HL-LHC upgrade (ATLAS and CMS) \cite{ATLAS2008, CMS2008, ATLAS_HGTD2020, CMS_MTD2019}, as well as prospective electron--positron colliders such as CEPC (\textit{Circular Electron Positron Collider}) \cite{CEPC2018} and FCC-ee (\textit{Future Circular Collider}) \cite{FCC2019}. Beyond accelerator-based physics, compact and magnetic-field-tolerant scintillation modules are essential for ground-based extensive air shower arrays---including the TAIGA/Tunka astrophysical complex \cite{TAIGA2020, TunkaGrande2017} and the LHAASO observatory \cite{LHAASO2019}---as well as for space-borne cosmic-ray missions developed at SINP MSU and within international collaborations (such as ``Nukleon'', ``Lomonosov'', and HERD) \cite{Nuklon2015, Lomonosov2016, HERD2021}.

In next-generation collider detectors such as the Circular Electron Positron Collider (CEPC)~\cite{CEPC_CDR_Vol2,CEPC_Muon_RD2024}, the muon and hadronic tail-catcher system alone encompasses an active area of $\sim 4780\text{ m}^2$ and requires more than $43{,}000$ readout channels when instrumented with conventional narrow scintillator strips to reach $\sigma_{r\phi, z} \approx 1.5\text{--}2.0\text{ cm}$ spatial resolution. At the same time, large-area plastic scintillation counters remain essential for ground-based astroparticle observatories, solar physics, and solar--terrestrial relations (``space weather'' monitoring), as well as studies of ultra-high-energy cosmic-ray interactions with the Earth's atmosphere within the developing ATHLET program and Tien Shan Mountain Station facilities~\cite{Chubenko2004_ATHLET,Britvich2006_ATHLET,Mukashev2022_TienShan,Shepetov2025_Hodoscope}. Developing a simplified, cost-effective readout architecture capable of providing sub-decimeter to few-centimeter two-dimensional localization across meter-scale plates with minimal channel count is therefore of high practical value across both accelerator and astroparticle domains.

\textbf{Novelty of the proposed methodology.} Previous four-channel coordinate-sensitive scintillation designs have relied either on vacuum PMTs mounted at the plate vertices~\cite{Tang2016} or on single SiPMs placed at the corners~\cite{Simhony2024}, while alternative high-precision approaches either require costly arrays of dozens of SiPMs distributed densely around a rectangular perimeter~\cite{Lv:2025csq} or employ multi-sided geometries with eight-channel SiPM readout tailored for compact, sub-millimeter beam-profile diagnostics~\cite{Eckert2022}. In contrast, the present study introduces peripheral light collection spanning all four lateral edges of a meter-scale counter ($100 \times 45\text{ cm}^2$) coupled to just four SiPM sensors.

The primary methodological contributions of this work are summarized below:
\begin{itemize}
 
    \item \textbf{Large-area scalability with minimal readout channels:} coupling edge-mounted wavelength-shifting (WLS) strips or optical fiber bundles along all four sides promotes uniform light transport and mitigates the severe non-linear edge distortions inherent to corner-readout geometries, enabling meter-scale coverage with only four electronics channels.

    \item \textbf{Energy-independent four-edge coordinate reconstruction:} combining baseline logarithmic amplitude ratios and four-sided signal asymmetry with a generalized two-dimensional Poisson maximum-likelihood estimator (MLE) decouples position estimation from particle energy loss, reduces central photostatistical uncertainties by $15\text{--}20\,\%$, improves coordinate linearity across the main fiducial volume,  and targets a spatial resolution better than $6\text{ cm}$ ($\sigma_{x,y} < 6\text{ cm}$) without relying on picosecond timing electronics.

    \item \textbf{Simplified assembly and magnetic-field immunity:} replacing vacuum PMTs with solid-state SiPMs and positioning WLS strips without optical glue across a $\sim 1\text{ mm}$ air gap ensures reliable operation inside strong magnetic fields, boosts anode radiant sensitivity by a factor of $7.7\text{--}10.0$ across the active blue--green emission bands ($422\text{--}510\text{ nm}$),    
and     provides a modular, serviceable assembly free from glue-joint aging.

    \item \textbf{Adaptable front-end electronics layout:} the modular light-extraction architecture allows SiPMs and preamplifiers to be mounted either directly on the detector perimeter or routed away from high-radiation environments via clear PMMA light guides.
\end{itemize}

The primary goal of this study is to establish the theoretical foundation for a two-dimensional coordinate reconstruction technique targeting a baseline spatial accuracy better than  $6\text{ cm}$ ($\sigma_{x,y} < 6\text{ cm}$) 
 in large-area scintillation counters with four-channel peripheral SiPM readout, and to outline a comprehensive bench-testing program for its validation.

The remainder of this paper is structured as follows. Section~\ref{sec:review} examines the methodological background combining multi-channel energy calibration with relative amplitude position sensing. Section~\ref{sec:math} details the analytical model, photostatistical error bounds, and 2D maximum-likelihood equations governing coordinate reconstruction. Section~\ref{sec:experiment} presents two engineering configurations of the full-scale prototype ($100 \times 45 \times 2\text{ cm}^3$) and describes the staged laboratory testing campaign using radioactive sources. Finally, Section~\ref{sec:conclusion} summarizes the key conclusions, and Appendix~\ref{app:specs} compiles reference optical spectra and a comparative photosensitivity evaluation of the readout components.
%========================================================

%========================================================
% 2 
%========================================================
\section{Methodological Background and Review of Existing Approaches}
\label{sec:review}
%========================================================

The core concept of the proposed approach is the concurrent enhancement of energy and position measurement precision in large-area scintillation counters (illustrated by a $100 \times 45\text{ cm}^2$ prototype) via peripheral light collection onto four silicon photomultipliers (SiPMs). Replacing traditional vacuum photomultiplier tubes (PMTs) with solid-state SiPM sensors is driven by their insensitivity to magnetic fields, compact footprint, and markedly superior photon detection efficiency within the emission spectrum of organic scintillators.

Because this peripheral readout geometry represents a new design, estimating its expected spatial accuracy beforehand requires drawing upon validated multi-channel amplitude reconstruction methods. Two foundational studies form the theoretical and experimental basis for the present work:

\begin{enumerate}
    \item \textbf{Reduction of measurement uncertainties via four-channel readout.} As demonstrated in \cite{Smirnov2025}, calibrating a BC-408 plastic scintillator plate using four PMTs (Hamamatsu R6236-01 featuring $54 \times 54\text{ mm}$ square photocathodes) yields significantly lower systematic and statistical uncertainties in energy deposition measurements than single- or dual-channel readout topologies \cite{Vo2008}.

    \item \textbf{Position reconstruction via signal amplitude ratios in large counters.} The seminal investigation in \cite{Barish1978} established that particle impact coordinates across a large-area scintillator ($5' \times 5' \times 1.5''$, corresponding to $152.4 \times 152.4 \times 3.8\text{ cm}^3$) can be effectively recovered by analyzing relative pulse amplitudes from three PMTs (RCA 6342A).
\end{enumerate}

\begin{figure}[htb!]
    \centering
    \includegraphics[width=0.95\textwidth]{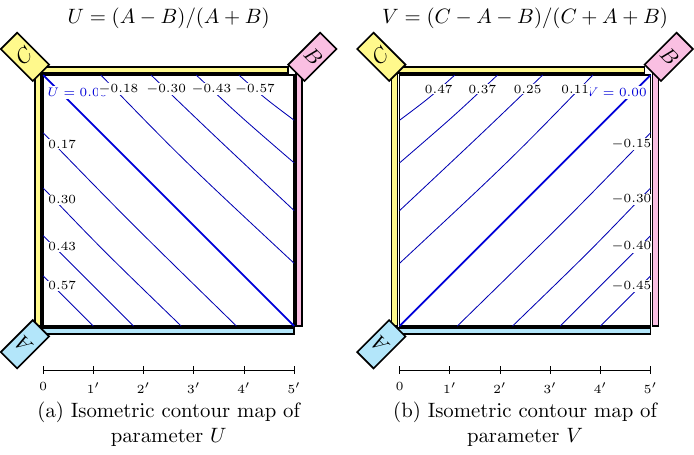}
    \caption{Illustration of the three-PMT relative amplitude reconstruction technique \cite{Barish1978} (the prime denotes the imperial foot: $1' = 30.48\text{ cm}$). Peripheral light-collection strips and their corresponding readout sensors are color-coded by channel: light blue (bottom edge) coupled to PMT~$A$, pink (right edge) coupled to PMT~$B$, and yellow (left and top edges) coupled to PMT~$C$.}
    \label{fig:barish_contours}
\end{figure}

\begin{figure}[htb!]
    \centering
    \begin{minipage}[b]{0.48\textwidth}
        \centering
        \includegraphics[width=\textwidth]{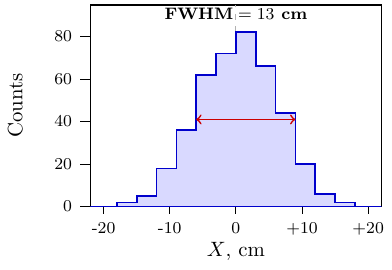}
        \par\vspace{4pt}
        (\textbf{a}) Longitudinal coordinate $X$ ($\sigma_x \approx 5.5\text{ cm}$).
    \end{minipage}
    \hfill
    \begin{minipage}[b]{0.48\textwidth}
        \centering
        \includegraphics[width=\textwidth]{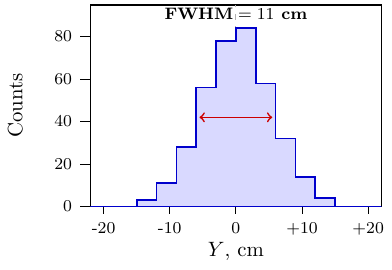}
        \par\vspace{4pt}
        (\textbf{b}) Transverse coordinate $Y$ ($\sigma_y \approx 4.7\text{ cm}$).
        %\vspace*{3mm}
    \end{minipage}
    \caption{Single-particle spatial resolution of the NE415 scintillation counter measured in a hadron test beam \cite{Barish1978}.}
    \label{fig:barish_res}
\end{figure}

In the setup described in \cite{Barish1978}, an acrylic scintillator produced by ``Polytech'' (comprising $96\,\%$ acrylic, $3\,\%$ naphthalene, $1\,\%$ PPO, and $0.01\,\%$ POPOP) was doped with a wavelength-shifting agent emitting in the green spectral region. Fig.~\ref{fig:barish_contours} illustrates how the position-sensitive variables $U$ and $V$ are derived from the three PMT signal ratios under $^{60}\text{Co}$ gamma-ray irradiation ($E_{\gamma 1} = 1.173\text{ MeV}$, $E_{\gamma 2} = 1.333\text{ MeV}$): panel~\textit{(a)} displays the isometric contour map of $U$ across the scintillator surface, whereas panel~\textit{(b)} depicts the corresponding isometric distribution for the orthogonal variable $V$. The resulting single-particle spatial resolution of the NE415 counter (expressed in centimeters), measured in a hadron test beam, is presented in Fig.~\ref{fig:barish_res}.

%==============================================
% Fig 1
%==============================================
%==============================================

%==============================================
% Fig 2
%==============================================
%==============================================

Synthesizing these methodological findings indicates that upgrading from an asymmetric three-PMT readout to a symmetric four-channel SiPM layout merges high-accuracy calorimetry with two-dimensional position sensing, targeting a spatial resolution better than 
$6\text{ cm}$  across meter-scale detector plates.
%========================================================

%========================================================
% 3
%========================================================
\section{Mathematical Model and Position Coordinate Reconstruction}
\label{sec:math}
%========================================================

To establish a mathematical description for localizing charged-particle hits within a scintillator plate of dimensions $L_x \times L_y$ ($L_x = 100.0\text{ cm}$, $L_y = 45.0\text{ cm}$), we define a right-handed Cartesian frame anchored at the upper-left corner $(X = 0,\, Y = 0)$, restricting the active coordinates to $x \in [0;\, L_x]$ and $y \in [0;\, L_y]$.

During laboratory calibration, any inherent channel-to-channel variations in SiPM gain or optical coupling efficiency are corrected either by tuning the individual bias overvoltages or by applying empirical normalization factors determined under central irradiation at $(x = L_x/2,\, y = L_y/2)$.

Furthermore, because the expected signal amplitude for a minimum ionizing particle does not exceed $N_{\text{p.e.}} \sim 15\text{--}64\text{ p.e.}$ per channel while the selected $6 \times 6\text{ mm}^2$ SiPMs contain $N_{\text{cells}} = 18\,980$ microcells (e.g., OnSemi MicroFC-60035-SMT), pixel saturation non-linearity ($N_{\text{p.e.}}/N_{\text{cells}} < 0.35\,\%$) is completely negligible. Similarly, correlated optical crosstalk ($\sim 10\text{--}15\,\%$ at nominal overvoltage) acts as a constant multiplicative gain factor across the linear dynamic range and is absorbed directly into the channel-specific normalization constants $K_i$ during central bench calibration.

The scintillation photons escaping through the perimeter are captured by four photosensors mapped to the respective plate boundaries and digitizer inputs as follows:
\begin{itemize}
    \item \textbf{Channels 1 and 2 (SiPM \#1, \#2):} opposing long edges $A$ ($y = L_y$) and $B$ ($y = 0$);
    \item \textbf{Channels 3 and 4 (SiPM \#3, \#4):} opposing short edges $C$ ($x = L_x$) and $D$ ($x = 0$).
\end{itemize}

Assuming a one-dimensional exponential light-attenuation law inside the bulk scintillator \cite{Stanek1994}, the detected photoelectron yield $N_{\text{p.e.}}$ and the corresponding peak signal amplitude $U_{i,\max}$ at each boundary depend on the path length from the emission vertex and the effective attenuation length $\lambda$:
% 3-4
\begin{alignat}{2}
    N_{\text{p.e.}}(A) &= K e^{-(L_y - y)/\lambda} = \frac{C}{e} U_{1,\max}, &\qquad
    N_{\text{p.e.}}(B) &= K e^{-y/\lambda} = \frac{C}{e} U_{2,\max}, \label{eq:sidesAB} \\
    N_{\text{p.e.}}(C) &= K e^{-(L_x - x)/\lambda} = \frac{C}{e} U_{3,\max}, &\qquad
    N_{\text{p.e.}}(D) &= K e^{-x/\lambda} = \frac{C}{e} U_{4,\max}, \label{eq:sidesCD}
\end{alignat}
where $K$ represents an effective normalization factor combining scintillation photon yield, geometric light-collection efficiency, and sensor quantum efficiency. Strictly speaking, in a finite two-dimensional plate, the geometric acceptance and the fraction of photons undergoing total internal reflection at the boundaries ($\theta_{\text{crit}} \approx 39^\circ$ for polystyrene, $n \approx 1.59$) depend on the emission coordinates $(x,y)$: as the hit approaches one edge, part of the internally reflected light is redirected toward orthogonal and opposing boundaries. Thus, exact channel equality holds along the symmetry axes ($x = L_x/2$, $y = L_y/2$), while off-center solid-angle and reflection variations are absorbed into the effective attenuation length $\lambda$ in the first-order 1D approximation and explicitly accounted for via the 2D spatial response functions $f_i(x,y)$ in Equation~\eqref{eq:mle}.

Computing the natural logarithm of the amplitude ratios from opposite edges cancels both the deposited energy and the factor $K$, decoupling the analytical expressions for the two orthogonal coordinates. 
Substituting a conservative effective attenuation length $\lambda = 12.0\text{ cm}$ (characteristic of injection-molded scintillator plates \cite{Stanek1994} and serving here as a lower-bound benchmark, whereas block-cast UPS-923A exhibits a substantially longer bulk attenuation length) yields the explicit reconstruction equations:
% 3-4
\begin{align}
    y &= \frac{\lambda}{2} \ln\left(\frac{U_{1,\max}}{U_{2,\max}}\right) + \frac{L_y}{2} = 6.0 \ln\left(\frac{U_{1,\max}}{U_{2,\max}}\right) + 22.5 \quad (\text{cm}), \label{eq:coordY} \\
    x &= \frac{\lambda}{2} \ln\left(\frac{U_{3,\max}}{U_{4,\max}}\right) + \frac{L_x}{2} = 6.0 \ln\left(\frac{U_{3,\max}}{U_{4,\max}}\right) + 50.0 \quad (\text{cm}). \label{eq:coordX}
\end{align}

Equations \eqref{eq:sidesAB}--\eqref{eq:sidesCD} serve as a first-order one-dimensional model that neglects secondary light attenuation during transit along the WLS strips or optical fibers toward the readout sensors (justified by their long effective attenuation lengths: $\lambda_{\text{att}} \approx 288\text{ cm}$ for WLS plates 
and tens of meters ($\sim 20\text{--}30\text{ m}$) for clear PMMA fibers, far exceeding the plate dimensions $L_{x,y}$).

Minor cross-talk between orthogonal coordinates induced by light propagation along the perimeter guides, together with pronounced optical non-linearities, solid-angle variations, and internal reflections within $1.5\text{--}2.0\text{ cm}$ margins along the plate edges ($x < 1.5\text{ cm}$, $x > 98.5\text{ cm}$, $y < 1.5\text{ cm}$, $y > 43.5\text{ cm}$), cause systematic coordinate compression near the boundaries. While these edge distortions can be partially mitigated using a two-dimensional calibration response matrix obtained from fine-grained $^{241}\text{Am}$ bench scans, the highest linearity and spatial accuracy are achieved within the central fiducial region ($1.5\text{ cm} \leq x \leq 98.5\text{ cm}$, $1.5\text{ cm} \leq y \leq 43.5\text{ cm}$).

To quantify the overall light-collection balance and govern the statistical uncertainty of the spatial reconstruction, we introduce the four-sided relative amplitude asymmetry parameter:
% 5
{\thickmuskip=2mu \medmuskip=1.5mu
\begin{equation}
    \frac{\Delta N}{N} = \frac{(N_A - N_B) + (N_C - N_D)}{N_A + N_B + N_C + N_D} = \frac{\Delta U}{U} = \frac{(U_{1,\max} - U_{2,\max}) + (U_{3,\max} - U_{4,\max})}{U_{1,\max} + U_{2,\max} + U_{3,\max} + U_{4,\max}}. 
    \label{eq:asym}
\end{equation}
}

As demonstrated by Equation~\eqref{eq:asym}, summing the signals from all four boundaries maximizes the statistical denominator (total collected light), thereby suppressing Poisson photoelectron fluctuations and supporting a target spatial resolution better than $6\text{ cm}$.

A conservative analytical estimate of the minimum expected light yield can be derived for a minimum ionizing particle (MIP) traversing the geometric center of the counter ($x = 50.0\text{ cm},\, y = 22.5\text{ cm}$). Given a mean energy loss of $\Delta E \approx 4.0\text{ MeV}$ across a $2\text{ cm}$ thick polystyrene plate with a scintillation yield of $\sim 10^4\text{ ph/MeV}$, roughly $N_{\gamma} \approx 4.0 \times 10^4$ primary photons are generated. In a planar two-dimensional approximation, each long boundary ($100\text{ cm}$) subtends an azimuthal capture angle of $\theta_{\text{long}} = 2\arctan(50/22.5) \approx 131.5^\circ$ (a geometric fraction of $131.5^\circ / 360^\circ \approx 0.365$) with photon path lengths $r(\phi)$ ranging from $22.5\text{ cm}$ to $\sqrt{50^2 + 22.5^2} \approx 54.8\text{ cm}$. Each short boundary ($45\text{ cm}$) subtends $\theta_{\text{short}} \approx 48.5^\circ$ (a fraction of $\approx 0.135$) with paths spanning $50.0\text{--}54.8\text{ cm}$. Adopting a realistic effective attenuation length $\lambda \approx 50\text{ cm}$ for block-cast UPS-923A polystyrene and integrating $e^{-r(\phi)/\lambda}$ over the capture angles yields average bulk survival factors of $\approx 0.55$ toward each long edge ($\sim 8.0 \times 10^3$ arriving photons) and $\approx 0.36$ toward each short edge ($\sim 1.9 \times 10^3$ arriving photons). Inside the WLS strips ($\lambda_{\text{wls}} \approx 288\text{ cm}$), re-emitted light splits equally in both directions: without an end reflector, only the forward half reaches the SiPM (transport efficiency $\eta_{\text{wls}} = 0.5\,e^{-L/(2\lambda_{\text{wls}})} \approx 0.42$ for the long strip and $0.46$ for the short strip), whereas adding a specular mirror ($R \approx 0.90$) at the far end recovers backward-propagating photons over longer paths (up to $1.5\,L$), raising $\eta_{\text{wls}}$ to $\approx 0.69$ and $0.82$, respectively. Assuming a conservative combined air-gap transfer, WLS trapping, and SiPM detection efficiency ($\text{PDE} \approx 40\,\%$) of $\varepsilon_{\text{opt}} \approx 0.45\,\%$, the baseline readout without end mirrors registers $\sim 15\text{ p.e.}$ per long-side channel and $\sim 3.5\text{--}4.0\text{ p.e.}$ per short-side channel ($N_{\text{p.e.}}^{\Sigma} \approx 38\text{ p.e.}$ total, increasing to $\sim 64\text{ p.e.}$ with end mirrors), ensuring reliable separation above the dark-noise floor.

In the Poisson photostatistical limit ($\sigma_{N_i} = \sqrt{N_i}$), the root-mean-square coordinate uncertainty derived from Equations~\eqref{eq:coordY}--\eqref{eq:coordX} is given by $\sigma_y = (\lambda/2)\sqrt{1/N_A + 1/N_B}$ and $\sigma_x = (\lambda/2)\sqrt{1/N_C + 1/N_D}$. For a MIP traversing the plate center ($N_A = N_B \approx 15\text{ p.e.}$), this yields $\sigma_y \approx 2.2\text{ cm}$ (improving further to $\sim 1.7\text{ cm}$ with end reflectors). Along the longitudinal axis, 
accounting for the $7.7\text{--}10.0$-fold gain in anode radiant sensitivity
(combining higher PDE and internal gain) of SiPMs over vacuum PMTs and the elevated dopant concentration of UPS-923A (providing $N_C = N_D \approx 3.5\text{--}4.0\text{ p.e.}$ even at the center), the statistical uncertainty stays within $\sigma_x \lesssim 4.5\text{--}4.8\text{ cm}$ in the 1D approximation and improves to $\sigma_x \approx 3.8\text{ cm}$ ($\sigma_y \approx 1.9\text{ cm}$) under 2D maximum-likelihood reconstruction. Combined with the smaller dimensions of the prototype compared to the $152.4 \times 152.4\text{ cm}^2$ counter in \cite{Barish1978} (where $\sigma_x \approx 5.5\text{ cm}$ and $\sigma_y \approx 4.7\text{ cm}$ were measured with three PMTs), this firmly substantiates the design resolution target of better than $6\text{ cm}$.

This analytical prediction is directly corroborated by the empirical benchmark of Barish et al.~\cite{Barish1978}, who experimentally achieved single-particle spatial resolutions of $\sigma_x \approx 5.5\text{ cm}$ and $\sigma_y \approx 4.7\text{ cm}$ in a hadron test beam (Fig.~\ref{fig:barish_res}) using a much larger $152.4 \times 152.4\text{ cm}^2$ scintillator counter read out by only three legacy vacuum PMTs. Compared to that 1978 baseline, the proposed prototype features a $5.2$-fold smaller active area ($100 \times 45\text{ cm}^2$), a symmetric four-channel peripheral readout (four sensors instead of three), a superior block-cast UPS-923A polystyrene radiator with higher intrinsic light yield and bulk transparency~\cite{Budagov2005,Artikov:2005mg}, and solid-state OnSemi SiPMs offering a $7.7\text{--}10.0$-fold ($8.6\times$ at $422\text{ nm}$) higher anode radiant sensitivity. Consequently, achieving a baseline spatial resolution better than $6\text{ cm}$ ($\sigma_{x,y} < 6\text{ cm}$) follows naturally from established experimental precedent and component scaling.

To overcome the limitations of the one-dimensional logarithmic approximation---particularly at small photoelectron counts ($n_i \lesssim 3\text{ p.e.}$) where $\ln(U_{3,\max}/U_{4,\max})$ exhibits increased variance and boundary non-linearity---the four-channel readout can be formulated as an overdetermined inverse problem for the hit coordinates $(x, y)$ and energy normalization $K$. In a realistic two-dimensional geometry, photons emitted at $(x, y)$ and striking boundary $i$ at coordinate $s \in [0, L_i]$ (measured from the SiPM end) traverse coupled path lengths: $r_i(x, y; s)$ in the bulk scintillator (with attenuation length $\lambda$) and $d_{\text{wls}}(s) = s$ along the WLS strip (with $\lambda_{\text{wls}}$). For example, for a hit at the plate center $(50, 22.5\text{ cm})$, photons reaching the near corner of a long edge travel $r \approx 54.8\text{ cm}$ in the scintillator and $0\text{ cm}$ in the strip; those hitting the edge midpoint travel $22.5\text{ cm}$ and $50\text{ cm}$, respectively; and those reaching the far corner travel $r \approx 54.8\text{ cm}$ and $100\text{ cm}$ (plus a reflected path $2L_i - s$ if an end mirror with reflectivity $R$ is mounted). Accordingly, the expected photoelectron yield in channel $i$ is modeled as $\mu_i(x, y, K) = K f_i(x, y)$, where the spatial response function integrates over all impact points $s$ along boundary $i$:
% 6 
\begin{equation}
    f_i(x, y) = \int_{0}^{L_i} w_i(x, y; s)\, e^{-r_i(x,y;s)/\lambda}\, \frac{1}{2}\!\left[e^{-s/\lambda_{\text{wls}}} + R\,e^{-(2L_i - s)/\lambda_{\text{wls}}}\right] ds,
    \label{eq:resp_int}
\end{equation}
where $w_i(x, y; s)$ is the local geometric acceptance factor (incorporating the subtended azimuthal angle element $d\phi/ds$ and boundary transmission). 

For the specific block-cast UPS-923A polystyrene radiator used in our prototype, the constant bulk attenuation length $\lambda$ in the factor $e^{-r_i/\lambda}$ of Equation~\eqref{eq:resp_int} is refined using the empirical distance-dependent Bulk Attenuation Length (BAL) parameterization measured directly for the scintillator's own emission spectrum on samples cut from the same UPS-923A block~\cite{Artikov:2005mg}:
% 7 
\begin{equation}
    \lambda_B(r) = A\left(1 - e^{-r/\lambda_0}\right) + B\,r,
    \label{eq:ups923a_att}
\end{equation}
where $A = 20.4 \pm 3.0\text{ cm}$, $\lambda_0 = 13.1 \pm 3.0\text{ cm}$, and $B = 0.42 \pm 0.02$~\cite{Artikov:2005mg}. The first term describes rapid self-absorption of the short-wavelength emission wing ($\lambda_{\text{em}} < 400\text{ nm}$) due to POPOP spectral overlap, while the linear term governs the gradual increase of transparency once the spectrum shifts to longer wavelengths. Across the characteristic photon path lengths in our $100 \times 45\text{ cm}^2$ plate ($r = 22.5\text{--}55\text{ cm}$ from the center to the boundaries, and up to $100\text{ cm}$ across the full length), Equation~\eqref{eq:ups923a_att} yields $\lambda_B \approx 26\text{--}43\text{ cm}$ (reaching $\approx 62\text{ cm}$ at $r = 100\text{ cm}$), substantiating our realistic $\lambda \approx 50\text{ cm}$ light-yield benchmark while confirming that the $\lambda = 12\text{ cm}$ analytical parameter serves as a strict lower-bound estimate.

While the geometric mean of opposing signals, $\sqrt{U_{1,\max} U_{2,\max}}$, provides a convenient leading-order coordinate-corrected estimator of the deposited energy $E_{\text{dep}}$, maximizing the four-channel Poisson log-likelihood function,
% 8 
\begin{equation}
    \ln \mathcal{L}(x, y, K) = \sum_{i=1}^{4} \Big[ n_i \ln \mu_i(x, y, K) - \mu_i(x, y, K) \Big],
    \label{eq:mle}
\end{equation}
simultaneously recovers $(x, y)$ and $E_{\text{dep}}$, avoids singularities at low photon statistics, and approaches the Cram\'er--Rao lower bound on spatial resolution~\cite{Cramer1946,Rao1945,Cowan1998}. 
In experimental data processing, the expected channel yield is generalized to $\mu_i(x, y, K) = K f_i(x, y) + b_i$, where $b_i$ denotes the mean dark-count and electronic pedestal background within the integration gate (determined independently from random-trigger runs), thereby eliminating estimation bias at low photoelectron statistics ($n_i \sim 3\text{--}4\text{ p.e.}$). Furthermore, in the regime $b_i \ll \mu_i$, differentiating Equation~\eqref{eq:mle} with respect to $K$ ($\partial \ln \mathcal{L} / \partial K = 0$) yields an exact analytical expression for the amplitude scale factor,
\begin{equation}
    \hat{K}(x, y) = \frac{\sum_{i=1}^{4} n_i}{\sum_{i=1}^{4} f_i(x, y)},
    \label{eq:k_hat}
\end{equation}
which reduces the three-parameter optimization to a smooth two-dimensional search over $(x, y)$. Initialized from the 1D logarithmic estimates~\eqref{eq:coordY}--\eqref{eq:coordX}, numerical maximization converges within $5\text{--}8$ iterations ($< 15\,\mu\text{s}$ on a standard CPU) and can be implemented in a real-time FPGA trigger via a precomputed 2D lookup table of $f_i(x, y)$.
In the Poisson photostatistical limit, the theoretical covariance matrix of the parameter vector $\boldsymbol{\theta} = (x, y, K)$ is bounded from below by the inverse of the $3 \times 3$ Fisher information matrix~\cite{Fisher1922,Fisher1925,Cowan1998}:
% 9 
\begin{equation}
\begin{aligned}
    & I_{\alpha\beta}(x, y, K) = \sum_{i=1}^{4} \frac{1}{\mu_i} \frac{\partial \mu_i}{\partial \theta_\alpha} \frac{\partial \mu_i}{\partial \theta_\beta}, \\[4pt]
    & \sigma_x \ge \sqrt{(I^{-1})_{xx}}, \qquad \sigma_y \ge \sqrt{(I^{-1})_{yy}}.
\end{aligned}
\label{eq:fisher}
\end{equation}
Evaluating Equation~\eqref{eq:fisher} across the plate reduces the central longitudinal uncertainty from $\sim 4.7\text{ cm}$ down to $\sigma_x \approx 4.0\text{ cm}$ (an $\sim 20\,\%$ algorithmic improvement without hardware changes) and mitigates position-reconstruction distortions across the central fiducial area, whereas near the plate edges and corners ($1.5\text{--}2.0\text{ cm}$ margins) internal reflections and steep solid-angle gradients inevitably degrade spatial resolution and require empirical calibration corrections.

Table~\ref{tab:zone_comp} compares the expected coordinate uncertainty and systematic behavior of the baseline 1D logarithmic estimators~\eqref{eq:coordY}--\eqref{eq:coordX} against the 2D maximum-likelihood reconstruction~\eqref{eq:mle} across distinct geometric regions of the counter.

%========================================================
% table 1 
%========================================================
\begin{table}[htb!]
    \caption{Analytical estimates (in the Poisson photostatistical limit) of spatial resolution and systematic bias across different active zones of the $100 \times 45\text{ cm}^2$ scintillator plate for the 1D logarithmic formulas~\eqref{eq:coordY}--\eqref{eq:coordX} and the 2D MLE method~\eqref{eq:mle}.}
    \label{tab:zone_comp}
    
    %\footnotesize
    \begin{tabularx}{\textwidth
}{@{}lC@{~}C@{~}L@{}}
        \toprule
        \textbf{Detector Zone} & \textbf{1D Formulas Equations~\eqref{eq:coordY}--\eqref{eq:coordX}} & \textbf{2D Model + MLE Equation~\eqref{eq:mle}} & \textbf{Physical / Statistical Origin of Improvement} \\
        \midrule
        Geometric center \newline ($x=50,\, y=22.5\text{ cm}$) & $\sigma_x \approx 4.7\text{ cm}$ \newline $\sigma_y \approx 2.2\text{ cm}$ & $\sigma_x \approx 4.0\text{ cm}$ \newline $\sigma_y \approx 1.9\text{ cm}$ & Avoids $\ln(n_C/n_D)$ singularities at low counts ($n_i \lesssim 4\text{ ph}$) \\
        \midrule
        Longitudinal periphery \newline ($x=15$ or $85\text{ cm}$) & $\sigma_x \approx 7.5\text{--}8.5\text{ cm}$ \newline (+ syst. shift) & $\sigma_x \approx 3.5\text{--}3.8\text{ cm}$ \newline (unbiased) & Accounts for $s$-coupled strip transport and long-edge yield \\
        \midrule
        Boundary margins \& corners \newline ($1.5\text{ cm}$ wide) & Fails (1D model breakdown) & Degraded (TIR \& edge effects) & Requires empirical calibration via 2D map $f_i(x,y)$ \\
        \bottomrule
    \end{tabularx}
    
\end{table}
%========================================================

It should be noted that scintillation photons undergoing multiple internal reflections off the long lateral boundaries ($A$ and $B$) before reaching the short ends ($C$ and $D$) partially dilute the longitudinal amplitude gradient while increasing total photon statistics. In the one-dimensional approximation, this geometric dilution is conservatively accounted for by adopting a short effective attenuation length ($\lambda = 12\text{ cm}$ rather than the $\approx 260\text{ cm}$ bulk value), whereas in the two-dimensional maximum-likelihood framework, the deterministic angular and reflection distribution is absorbed directly into the calibrated spatial response functions $f_i(x, y)$ measured during the fine-grained $^{241}\text{Am}$ bench scan.

\begin{figure}[htb!]
    \centering
    \begin{minipage}[t]{0.485\textwidth}
        \centering
        \includegraphics[width=\textwidth]{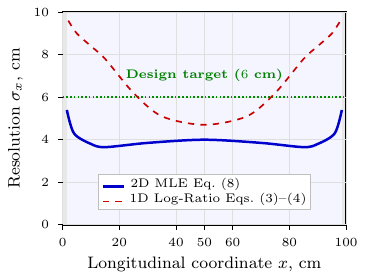}
        \par\vspace{4pt}
        (\textbf{a}) Longitudinal resolution $\sigma_x(x)$ at $y = 22.5\text{ cm}$.
    \end{minipage}
    \hfill
    \begin{minipage}[t]{0.485\textwidth}
        \centering
        \includegraphics[width=\textwidth]{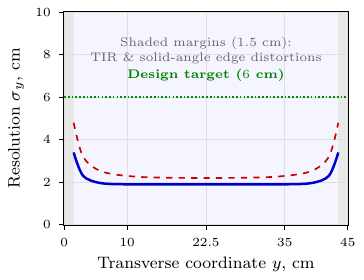}
        \par\vspace{4pt}
        (\textbf{b}) Transverse resolution $\sigma_y(y)$ at $x = 50.0\text{ cm}$.
    \end{minipage}
    \caption{Projected spatial resolution profiles across the $100 \times 45\text{ cm}^2$ prototype plate in the Poisson photostatistical limit: (\textbf{a})~longitudinal resolution $\sigma_x(x)$ along the plate centerline ($y = 22.5\text{ cm}$); (\textbf{b})~transverse resolution $\sigma_y(y)$ across the plate midpoint ($x = 50.0\text{ cm}$). Solid blue curves show the 2D maximum-likelihood reconstruction~\eqref{eq:mle}, dashed red curves show the baseline 1D logarithmic estimators~\eqref{eq:coordY}--\eqref{eq:coordX}, and vertical gray bands indicate the $1.5\text{ cm}$ peripheral margins affected by total internal reflection.}
    \label{fig:spatial_res_profile}
\end{figure}

Figure~\ref{fig:spatial_res_profile} illustrates the projected spatial resolution profiles $\sigma_x(x)$ and $\sigma_y(y)$ across the active area of the $100 \times 45\text{ cm}^2$ prototype in the Poisson photostatistical limit, comparing the baseline one-dimensional logarithmic estimators~\eqref{eq:coordY}--\eqref{eq:coordX} with the two-dimensional maximum-likelihood reconstruction~\eqref{eq:mle}. Whereas the 1D approximation degrades above the $6\text{ cm}$ design threshold toward the longitudinal ends ($x \lesssim 20\text{ cm}$ and $x \gtrsim 80\text{ cm}$) due to low distant-edge photon statistics and boundary reflections, the 2D MLE method maintains $\sigma_x \approx 3.5\text{--}4.0\text{ cm}$ and $\sigma_y \approx 1.8\text{--}1.9\text{ cm}$ across the entire central fiducial volume.

%========================================================
% Fig 3
%========================================================
%========================================================

\begin{figure}[htb!]
    \centering
    \begin{minipage}[t]{0.485\textwidth}
        \centering
        \includegraphics[width=\textwidth]{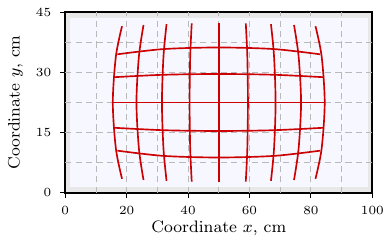}
        \par\vspace{4pt}
        (\textbf{a}) 1D logarithmic method Equations~\eqref{eq:coordY}--\eqref{eq:coordX}.
    \end{minipage}
    \hfill
    \begin{minipage}[t]{0.485\textwidth}
        \centering
        \includegraphics[width=\textwidth]{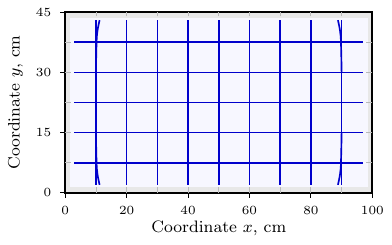}
        \par\vspace{4pt}
        (\textbf{b}) 2D MLE reconstruction Equation~\eqref{eq:mle}.
    \end{minipage}
    \caption{Two-dimensional coordinate reconstruction linearity maps $(x_{\text{rec}}, y_{\text{rec}})$ across the $100 \times 45\text{ cm}^2$ scintillator plate compared against the true rectangular reference grid (dashed gray lines, $\Delta x = 10\text{ cm}$, $\Delta y = 7.5\text{ cm}$): (\textbf{a})~systematic pincushion-like coordinate compression toward the plate center produced by the 1D logarithmic estimators~\eqref{eq:coordY}--\eqref{eq:coordX}; (\textbf{b})~unbiased linearity recovered across the central fiducial volume by the 2D maximum-likelihood reconstruction~\eqref{eq:mle} (shaded gray borders denote the $1.5\text{ cm}$ peripheral total-internal-reflection, TIR, margins).}
    \label{fig:linearity_map}
\end{figure}

To visualize the systematic edge distortions summarized in Table~\ref{tab:zone_comp}, Fig.~\ref{fig:linearity_map} compares the reconstructed two-dimensional coordinate grids $(x_{\text{rec}}, y_{\text{rec}})$ across the $100 \times 45\text{ cm}^2$ active area for both reconstruction algorithms. Whereas the one-dimensional logarithmic estimators~\eqref{eq:coordY}--\eqref{eq:coordX} exhibit characteristic pincushion-like coordinate compression toward the plate center near the longitudinal ends and corners due to total internal reflection and orthogonal edge cross-talk (panel~a), the two-dimensional maximum-likelihood estimator~\eqref{eq:mle} restores unbiased spatial linearity across the entire fiducial volume (panel~b).

% ==========================================================
% Fig 4
% ==========================================================
%========================================================

%========================================================

%========================================================
% 4 
%========================================================
\section{Prototype Design and Experimental Program}
\label{sec:experiment}
%========================================================

Experimental validation of the proposed position-reconstruction technique entails constructing and benchmarking two engineering variants of a full-scale scintillation counter prototype measuring $100 \times 45 \times 2\text{ cm}^3$. The detector design draws directly upon the engineering heritage at JINR,  established during the development and serial fabrication of muon veto counters for the CDF~II experiment (Tevatron, FNAL, USA), which demonstrated long-term operational stability across multi-year collider runs \cite{Budagov2005}. Since those counters employed  compact, magnetic-field-resistant Hamamatsu H5783 photomultiplier tube assemblies (Hamamatsu Photonics, Japan) as photosensors, this specific PMT model is adopted as the baseline reference for the comparative photosensitivity analysis presented in Appendix~\ref{app:specs}.

To investigate how different light-extraction geometries impact spatial and energy resolution, the prototype is built in two modular, glueless peripheral readout versions, both separated from the lateral scintillator edges by an air gap of $\sim 1\text{ mm}$:
\begin{itemize}
    \item \textbf{Configuration A (glueless WLS strip readout):} scintillation photons escaping from the lateral boundaries are captured by $45\text{ cm}$ and $100\text{ cm}$ wavelength-shifting (WLS) strips mounted alongside the plate edges across the $\sim 1\text{ mm}$ air gap. Avoiding permanent optical gluing makes the prototype serviceable---allowing WLS strips to be readily replaced or upgraded without risking damage to the scintillator edges, while preventing long-term aging, yellowing, or mechanical stress cracking of the glue joint. Physically, preserving the scintillator--air interface maintains the critical angle for total internal reflection ($\theta_{\text{crit}} \approx 39^\circ$ for polystyrene, $n \approx 1.59$); this optical decoupling reflects a fraction of photons back into the plate bulk, preventing local over-illumination near the readout edges and improving spatial light-collection uniformity while minimizing geometric losses. Compared to direct optical coupling, the net light yield remains fully sufficient due to the $7.7\text{--}10.0$-fold advantage in anode radiant sensitivity over vacuum PMTs across the $422\text{--}510\text{ nm}$ emission bands (see Appendix~\ref{app:specs}).
    \item \textbf{Configuration B (PMMA optical fiber readout):} light from each of the four edges is guided across the same $\sim 1\text{ mm}$ air gap by a tightly packed ribbon of $20$ clear PMMA fibers ($1.0\text{ mm}$ diameter), adapting the proven light-collection layout of the CDF~II veto counters \cite{Budagov2005}.
\end{itemize}

The key design and readout specifications of the $100 \times 45 \times 2\text{ cm}^3$ scintillation detector prototype are summarized in Table~\ref{tab:proto_specs}.

%========================================================
% Table 2: Summary Table of Prototype Specifications
%========================================================
\begin{table}[htb!]
    \caption{Key design and readout specifications of the $100 \times 45 \times 2\text{ cm}^3$ scintillation detector prototype.}
    \label{tab:proto_specs}
    
    %\footnotesize
    \begin{tabularx}{\textwidth
}{@{}l@{~}L@{}}
        \toprule
        \textbf{Subsystem / Parameter} & \textbf{Design Specification} \\
        \midrule
        Active radiator & Block-cast polystyrene UPS-923A ($100 \times 45 \times 2.0\text{ cm}^3$) \\
        Scintillator dopants & $2.0\,\%$ PTP (primary) + $0.03\,\%$ POPOP (shifter, $\lambda_{\max} \approx 422\text{ nm}$) \\
        Optical housing & Light-tight enclosure lined with diffuse Tyvek or aluminized Mylar \\
        Perimeter coupling & Modular glueless interface across a $\sim 1\text{ mm}$ air gap \\
        Configuration A guides & $20 \times 10\text{ mm}^2$ WLS strips ($\lambda_{\text{em}} = 480, 510\text{ nm}$) with $45^\circ$ polished bevel \\
        Configuration B guides & Ribbon of $20$ clear PMMA fibers ($\varnothing 1.0\text{ mm}$, $\lambda_{\text{att}} \approx 22\text{ m}$) per edge \\
        Photosensors & $4 \times$ OnSemi MicroFC-60035-SMT SiPMs ($6 \times 6\text{ mm}^2$ active, $U_{\text{op}} \approx 27.0\text{ V}$) \\
Front-end & $4$-channel fast dual-output preamplifiers + opposing-side coincidence ($3\text{--}4\text{ p.e.}$, $\Delta t \approx 15\text{--}20\text{ ns}$) \\
%        Front-end & $4$-channel fast dual-output preamplifiers + opposing-side coincidence ($3\text{--}4\text{ p.e.}$) \\
        Digitization & $1\text{--}5\text{ GS/s}$ waveform digitizer ($\ge 250\text{ MHz}$ bandwidth; $4$-ch $Q$ / $8$-ch $Q+T$) \\
        \bottomrule
    \end{tabularx}
    
\end{table}
%========================================================

\begin{figure}[htb!]
    \centering
    \includegraphics[width=0.85\textwidth]{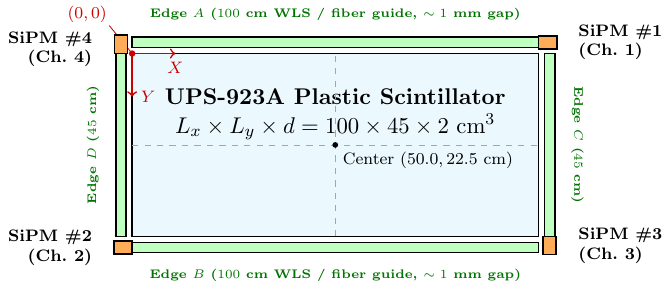}
    \caption{Schematic top view of the $100 \times 45 \times 2\text{ cm}^3$ UPS-923A scintillation detector prototype, showing the lateral boundaries ($A$--$D$), the peripheral light-collection guides separated by a $\sim 1\text{ mm}$ air gap, the coordinate origin $(0,0)$, and the four readout channels ($\text{SiPM~\#1--\#4}$).}
    \label{fig:prototype_layout}
\end{figure}

\begin{figure}[htb!]
    \centering
    \begin{minipage}[t]{0.485\textwidth}
        \centering
        \includegraphics[width=\textwidth]{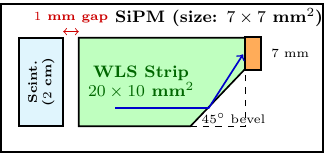}
        \par\vspace{4pt}
        (\textbf{a}) Configuration~A: $45^\circ$-beveled WLS strip.
    \end{minipage}
    \hfill
    \begin{minipage}[t]{0.485\textwidth}
        \centering
        \includegraphics[width=\textwidth]{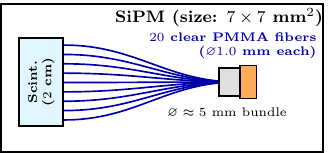}
        \par\vspace{4pt}
        (\textbf{b}) Configuration~B: $20$ clear PMMA fiber ribbon.
    \end{minipage}
    \caption{Cross-sectional coupling geometries at the scintillator perimeter: (\textbf{a})~Configuration~A, featuring a $20 \times 10\text{ mm}^2$ WLS strip machined with a $45^\circ$ polished bevel that tapers its height from $20\text{ mm}$ to $7\text{ mm}$ onto the $7.0 \times 7.0\text{ mm}^2$ (active area $6.0 \times 6.0\text{ mm}^2$) SiPM; (\textbf{b})~Configuration~B, featuring a ribbon of $20$ clear PMMA fibers ($\varnothing 1.0\text{ mm}$) bundled to $\varnothing \approx 5\text{ mm}$.}
    \label{fig:coupling_details}
\end{figure}

The overall engineering layout of the $100 \times 45 \times 2\text{ cm}^3$ UPS-923A scintillation counter prototype is presented in Fig.~\ref{fig:prototype_layout}, illustrating the boundary assignments ($A$--$D$), the Cartesian coordinate frame anchored at the upper-left corner $(0,0)$, the $\sim 1\text{ mm}$ peripheral air gap, and the channel mapping of the four corner-routed readout sensors ($\text{SiPM~\#1--\#4}$). The detailed optical edge-coupling geometries for both prototype variants are shown in Fig.~\ref{fig:coupling_details}: panel~(a) depicts Configuration~A, where a $20 \times 10\text{ mm}^2$ WLS strip is tapered via a machined and polished $45^\circ$ bevel from $20\text{ mm}$ down to $7\text{ mm}$ for direct, glueless coupling onto the $7.0 \times 7.0\text{ mm}^2$ SiPM  window, while panel~(b) illustrates Configuration~B, in which a flat ribbon of $20$ clear PMMA fibers ($\varnothing 1.0\text{ mm}$ each) is gathered into a circular bundle ($\varnothing \approx 5\text{ mm}$) to match the photodetector aperture.

% ==========================================================
% Fig 5
% ==========================================================
% ==========================================================

% ==========================================================
% Fig 6:  
% ==========================================================
%========================================================

To suppress light leakage through the broad faces of the scintillator and improve collection uniformity, the entire assembly is enclosed in a light-tight housing lined with either a diffuse reflector (such as Tyvek) or aluminized Mylar, which simultaneously shields the SiPMs from ambient light that would otherwise elevate dark current.

The active radiator is fabricated from UPS-923A plastic scintillator (\textit{Ukrainian Plastic Scintillator}, Institute for Scintillation Materials of NAS of Ukraine, Kharkiv), formulated from a polystyrene base doped with $2.0\,\%$ primary fluor PTP and $0.03\,\%$ secondary shifter POPOP. 

Because a meter-scale counter ($100 \times 45\text{ cm}^2$) relies on light propagation over distances of $22.5\text{--}100\text{ cm}$ before reaching the peripheral guides, the optical transparency and scintillation yield of the radiator are critical. Unlike the injection-molded scintillator tiles used in the ATLAS Tile Calorimeter~\cite{Stanek1994,TileCal_Optics,Shalyugin2026}, block-cast UPS-923A offers superior optical homogeneity, a substantially longer bulk attenuation length, higher light output, and slower natural aging~\cite{Budagov2005,Artikov:2005mg}. Table~\ref{tab:scint_comp} summarizes the key physical and optical parameters of both scintillator grades.

% ==========================================================
% Table 3
% ==========================================================
\begin{table}[htb!]
    \caption{Comparison of physical, optical, and timing properties between the injection-molded scintillator tiles used in the ATLAS Tile Calorimeter~\cite{Stanek1994,TileCal_Optics} and the block-cast UPS-923A plastic scintillator proposed for the present detector~\cite{Budagov2005,Artikov:2005mg}.}
    \label{tab:scint_comp}
    
    \begin{tabularx}{\textwidth
}{@{}l@{~}L@{~}L@{}}
        \toprule
        \textbf{Parameter} & \textbf{ATLAS TileCal Tiles} & \textbf{Proposed Prototype (UPS-923A)} \\
        \midrule
        Polymer base & Polystyrene (PSM-115 / BASF 165H) & Block-polymerized polystyrene \\
        Manufacturing technology & Injection molding & Bulk (block) casting \& machining \\
        Primary / secondary dopants & $1.5\,\%$ PTP + $0.044\text{--}0.05\,\%$ POPOP & $2.0\,\%$ PTP + $0.03\,\%$ POPOP \\
        Peak emission wavelength, $\lambda_{\max}$ & $\approx 420\text{ nm}$ & $\approx 422\text{ nm}$ \\
        Light yield (vs. anthracene) & $\sim 45\text{--}50\,\%$ ($\sim 7\text{--}8 \times 10^3\text{ ph/MeV}$) & $\sim 60\,\%$ ($\sim 1.0 \times 10^4\text{ ph/MeV}$) \\
        Effective tile attenuation length & $\sim 12\text{--}40\text{ cm}$ (geometry-limited) & $\sim 50\text{ cm}$ (realistic 2D plate eff.) \\
        Bulk attenuation length (BAL) & $\sim 40\text{--}80\text{ cm}$ (molded) & $\approx 260\text{ cm}$ (at $441\text{ nm}$) \\
        Pulse rise / decay time & $\sim 1.0\text{ ns}$ / $\sim 2.5\text{--}3.0\text{ ns}$ & $< 0.8\text{ ns}$ / $\sim 2.0\text{--}2.5\text{ ns}$ \\
        Optical homogeneity \& aging & Surface micro-stress from molding & High bulk uniformity; $2\times$ slower aging \\
        Typical module dimensions & $10\text{--}19 \times 20\text{--}40 \times 0.3\text{ cm}^3$ & $100 \times 45 \times 2.0\text{ cm}^3$ \\
        \bottomrule
    \end{tabularx}
    
\end{table}
% ==========================================================

As follows from Table~\ref{tab:scint_comp}, the combined $\sim 25\text{--}35\,\%$ increase in intrinsic scintillation yield ($\sim 1.0 \times 10^4\text{ ph/MeV}$ vs. $7\text{--}8 \times 10^3\text{ ph/MeV}$)  and the substantially longer bulk attenuation length of block-cast UPS-923A directly translate into a higher number of detected photoelectrons $N_{\text{p.e.}}$ at all four readout channels compared to injection-molded TileCal scintillators. Since photostatistical coordinate uncertainties scale inversely with the square root of the collected signal ($\sigma_{x,y} \propto 1/\sqrt{N_{\text{p.e.}}}$), this enhanced light yield provides an immediate improvement in spatial resolution and suppresses low-count fluctuations across the entire meter-scale active area.

Channel equalization and spatial linearity studies for both prototype versions are conducted on a dedicated laboratory test stand 
using three radioactive sources: $^{241}\text{Am}$ ($59.5\text{ keV}$ gamma rays or $5.5\text{ MeV}$ alpha particles) for localized scans with sub-millimeter positional reference, alongside $^{22}\text{Na}$ and $^{60}\text{Co}$ gamma sources
for bulk excitation and combined charge-to-time calibration.

From an instrumentation and cost-efficiency perspective, each SiPM sensor is coupled to a compact, low-noise fast amplifier featuring two parallel outputs (feeding the first and second measurement stages while preserving the intrinsic rising edge of the scintillation pulse), followed by waveform digitization at sampling rates of $1\text{--}5\text{ GS/s}$ (with an analog bandwidth of $\ge 250\text{ MHz}$).  Restricting the readout of a $0.45\text{ m}^2$ detector module to only four peripheral channels—rather than instrumenting the perimeter with dense multi-SiPM arrays—reduces front-end electronics, cabling, and digitizer channel costs by more than an order of magnitude while maintaining low power dissipation and high system reliability for large-scale collider and astroparticle deployments.

To ensure high detection efficiency for low-energy calibration signals (such as $^{241}\text{Am}$) at the far corners of the $100\text{ cm}$ radiator, a low discriminator threshold of $3\text{--}4\text{ p.e.}$ is applied per channel. Although a $6 \times 6\text{ mm}^2$ SiPM exhibits a room-temperature dark count rate (DCR) of $\sim 1.5\text{--}3\text{ MHz}$ at the $0.5\text{ p.e.}$ level, raising the threshold to $3\text{--}4\text{ p.e.}$ suppresses the single-channel noise rate to $R_{\text{single}} \lesssim 10^2\text{--}10^3\text{ Hz}$ (accounting for optical crosstalk of $\sim 7\text{--}10\%$). Requiring an opposing-side coincidence within a narrow time window of $\Delta t \approx 15\text{--}20\text{ ns}$ (matched to the light propagation time across the $100\text{ cm}$ plate) reduces the accidental trigger rate to $R_{\text{acc}} = 2 R_{\text{single}}^2 \Delta t < 0.04\text{ Hz}$. Furthermore, within a typical charge-integration gate of $\tau_{\text{gate}} \approx 50\text{--}100\text{ ns}$, dark noise contributes an average of only $\sim 0.1\text{--}0.3\text{ p.e.}$ ($\sigma_{\text{noise}} \lesssim 0.5\text{ p.e.}$), having a negligible impact on both energy resolution and timing pick-off.
%========================================================

%========================================================
% 4.1
%========================================================
\subsection{Staged Implementation and Bench-Testing Plan}
\label{subsec:realization}
%========================================================

The experimental campaign is structured into three sequential fabrication, measurement, and analysis phases:
\begin{enumerate}
    \item \textbf{Fabrication and optical finishing of components.}      First, the ends of all $80$ PMMA fibers    ($20$ per prototype edge) undergo mechanical grinding, while the $45^\circ$ beveled readout ends and flat end faces of the WLS strips receive final optical polishing to ensure efficient internal reflection and minimize interface transmission losses.
    \item \textbf{Laboratory data acquisition with radioactive sources.} Signals from the OnSemi MicroFC-60035-SMT (or MicroFJ-60035-SMT) SiPMs are recorded across two measurement stages: first using a 4-channel digitizer dedicated to pulse-height spectroscopy, and subsequently with an 8-channel digitizer enabling simultaneous amplitude and timing readout. Single-photoelectron dark counts are rejected by applying a discrimination threshold of $3\text{--}4\text{ p.e.}$ combined with coincidence logic between opposing detector sides. During this phase, a systematic longitudinal scan of the counter is executed:
    \begin{itemize}
\item fine-grained position mapping using a collimated $^{241}\text{Am}$ source across both the central and peripheral zones (registering $59.5\text{ keV}$ gamma rays through the light-tight wrapping or $5.5\text{ MeV}$ alpha particles through a thin entrance window), with a $10\text{ cm}$ step in the central region, a $1\text{ cm}$ step in the peripheral zone, and an exposure time of $10\text{ min}$ per point;
        \item acquisition of charge and timing distributions under $^{60}\text{Co}$ gamma irradiation;
        \item measurements with a $^{22}\text{Na}$ electron/positron/gamma source, incorporating an auxiliary trigger counter in coincidence whenever background rejection and selection of back-to-back annihilation photons are required.
    \end{itemize}
    Because a full multi-point scan at $10\text{ min}$ per position spans over $13\text{ hours}$ of continuous acquisition, ambient temperature is monitored throughout the run alongside periodic reference checks at the plate center $(50.0, 22.5\text{ cm})$ to compensate for the SiPM breakdown-voltage temperature coefficient ($\approx 21.5\text{ mV}/^\circ\text{C}$ for the MicroFC series).
    \item \textbf{Offline data analysis and performance evaluation.} In the final stage, digitized waveforms undergo software filtering and channel-by-channel gain calibration, followed by two-dimensional coordinate reconstruction via Equations~\eqref{eq:coordY}--\eqref{eq:asym} and the 2D MLE method~\eqref{eq:mle} to extract the final spatial and energy resolutions for both readout configurations.
\end{enumerate}

Utilizing precision timing data during the second readout stage will provide additional suppression of SiPM dark noise through time-coincidence gating and allow independent cross-validation of the amplitude-derived coordinates via time-of-flight measurements.
Specifically, for an effective light propagation velocity $v_{\text{eff}} = c / n_{\text{eff}} \approx 17\text{--}18\text{ cm/ns}$ in clear PMMA fibers (Configuration~B), achieving a complementary longitudinal timing resolution of $\sigma_{x,T} = (v_{\text{eff}}/2)\,\sigma_{\Delta t} \approx 2.5\text{ cm}$ requires a differential arrival-time precision of $\sigma_{\Delta t} \approx 280\text{--}300\text{ ps}$ between opposing channels, which is well within the capability of a $1\text{--}5\text{ GS/s}$ waveform digitizer.

\begin{figure}[htb!]
    \centering
    \includegraphics[width=0.95\textwidth]{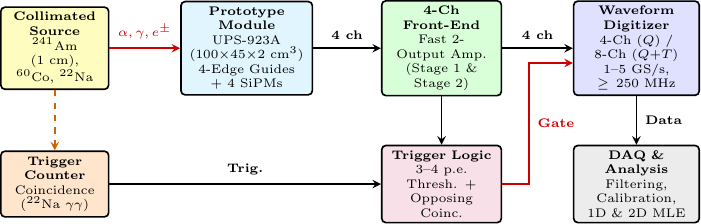}
    \caption{Block diagram of the laboratory test bench and four-channel readout electronics: collimated radioactive sources ($^{241}\text{Am}$, $^{60}\text{Co}$, or $^{22}\text{Na}$ with an auxiliary coincidence trigger counter), the $100 \times 45 \times 2\text{ cm}^3$ UPS-923A scintillation prototype with four peripheral OnSemi SiPMs, four fast 2-output amplifiers, opposing-side coincidence trigger logic ($3\text{--}4\text{ p.e.}$ threshold), two-stage waveform digitization ($1\text{--}5\text{ GS/s}$, $\ge 250\text{ MHz}$), and offline 1D/2D MLE coordinate reconstruction.}
    \label{fig:daq_block}
\end{figure}

The complete layout of the laboratory test bench, trigger coincidence logic, and four-channel waveform digitization chain is summarized in Fig.~\ref{fig:daq_block}.

% ==========================================================
% Fig 7
% ==========================================================
%========================================================

%========================================================
% 5
%========================================================
\section{Summary and Outlook}
\label{sec:conclusion}
%========================================================

This paper formulates and substantiates a methodological proposal for achieving a design spatial resolution better than
$6\text{ cm}$  in large-area plastic scintillation detectors using four-channel peripheral readout with silicon photomultipliers (SiPMs). Historically, large-scale scintillation counters in particle physics have been restricted to trigger, veto, or calorimetric roles, while fine spatial localization required segmenting the active medium into numerous cells with a corresponding surge in electronics channel count. The proposed detector concept eliminates this trade-off by integrating high detection efficiency, energy measurement, and two-dimensional position reconstruction within a single, compact counter module.
In particular, this architecture is ideally suited for large-area cosmic-ray and muon veto systems (such as external veto shields at NICA, CEPC, FCC-ee, rare-decay experiments, and space-borne anti-coincidence detectors), where localizing a background hit within $\sim 2\text{--}4\text{ cm}$ allows spatial track matching with inner detectors rather than vetoing the entire module, thereby minimizing dead-time losses while keeping channel count minimal.

The core strength of this design stems from combining a dedicated reconstruction algorithm with an optimized optical readout layout. Evaluating logarithmic amplitude ratios alongside four-sided relative signal asymmetry decouples position estimation from particle energy loss and suppresses photostatistical fluctuations. Simultaneously, substituting solid-state SiPMs for vacuum PMTs in conjunction with streamlined edge light collection ensures immunity to strong magnetic fields, lowers overall system cost, 
and delivers a $7.7\text{--}10.0$-fold enhancement in anode radiant sensitivity across the active blue--green emission bands ($422\text{--}510\text{ nm}$).

The outlined bench-testing campaign for the full-scale prototype ($100 \times 45 \times 2\text{ cm}^3$), 
establishes a practical pathway toward standardized, robust, and economical scintillation modules. Cross-checking the upcoming laboratory scan data against detailed optical photon-tracking simulations in Geant4 will enable final validation of the coordinate response matrix and calibration corrections.

It should be emphasized that the baseline spatial-resolution estimates ($\sigma_x \sim 4.7\text{ cm}$ and $\sigma_y \sim 2.2\text{ cm}$ at the plate center) represent a conservative photostatistical lower bound rather than an optimistic projection. Specifically, they are evaluated using simple 1D analytical charge ratios under unglued, air-coupled edge conditions ($\sim 1\text{ mm}$ air gap) with open WLS strip ends and a reduced effective attenuation length ($L_{\text{eff}} \approx 50\text{ cm}$ vs. $\approx 260\text{ cm}$ bulk attenuation length). Beyond this conservative $6\text{ cm}$ (RMS, $\sigma_{x,y} < 6\text{ cm}$) design target, the central resolutions $\sigma_x$ and $\sigma_y$ can be improved down to $\sim 4.0\text{ cm}$ and $\sim 1.9\text{ cm}$ purely algorithmically via 2D maximum-likelihood reconstruction,  and further pushed down to $\sim 2.2\text{--}2.5\text{ cm}$ ($\sigma_x$) and $\sim 1.1\text{--}1.3\text{ cm}$ ($\sigma_y$)  through targeted optical and timing upgrades without increasing the readout channel count. Key avenues for performance optimization include:
\begin{itemize}
    \item \textbf{2D maximum-likelihood reconstruction:} replacing the one-dimensional analytical approximations \eqref{eq:coordY}--\eqref{eq:coordX} with the four-channel Poisson maximum-likelihood estimator \eqref{eq:mle} based on the calibrated spatial response model \eqref{eq:resp_int}, which reduces central uncertainties by $\sim 15\text{--}20\,\%$ (to $\sigma_x \approx 4.0\text{ cm}$ and $\sigma_y \approx 1.9\text{ cm}$) and improves coordinate linearity across the main fiducial volume (while edge and corner margins remain subject to total-internal-reflection distortions).    
    \item \textbf{Optical and hardware enhancements:} placing aluminized Mylar or specular reflectors (e.g., 3M ESR) on the uninstrumented ends of the WLS strips to recover backward-propagating light ($\times 1.4\text{--}1.6$ signal boost, lowering $\sigma_x$ to $\sim 3.1\text{--}3.4\text{ cm}$ and $\sigma_y$ to $\sim 1.5\text{--}1.6\text{ cm}$), replacing the air gap with optical coupling gel/grease to reduce Fresnel and total internal reflection losses at the interface (an additional $\sim 30\text{--}50\,\%$ light gain, lowering $\sigma_x$ to $\sim 2.5\text{--}2.8\text{ cm}$ and $\sigma_y$ to $\sim 1.2\text{--}1.4\text{ cm}$), and operating the SiPMs at higher overvoltage ($V_{\text{br}} + 4.5\text{--}5.0\text{ V}$) to maximize PDE.
    \item \textbf{Combined charge-and-timing ($Q + T$) analysis:} utilizing the 8-channel digitizer during the second testing phase to supplement amplitude-based coordinates with differential arrival-time measurements. Because scintillation decay ($\tau_{\text{scint}} \approx 2\text{--}2.5\text{ ns}$), secondary WLS re-emission ($\tau_{\text{wls}} \approx 7\text{--}8\text{ ns}$ in Configuration~A), and path-length spread between direct corner trajectories and wall reflections introduce a timing jitter of $\sim 1\text{--}3\text{ ns}$ at low photon statistics, timing data provide a moderate complementary constraint (most effective in Configuration~B using direct PMMA fibers without WLS re-emission delay), refining central resolutions to $\sigma_x \sim 2.2\text{--}2.5\text{ cm}$ and $\sigma_y \sim 1.1\text{--}1.3\text{ cm}$.
\end{itemize}

Table~\ref{tab:res_upgrade} summarizes the projected improvement in longitudinal ($\sigma_x$) and transverse ($\sigma_y$) spatial resolutions at the plate center ($x = 50\text{ cm},\, y = 22.5\text{ cm}$) across these successive optimization stages.

%========================================================
% Table 4: Optimization stages for both coordinates (x and y)
%========================================================
\begin{table}[htb!]
    \caption{Projected longitudinal ($\sigma_x$) and transverse ($\sigma_y$) spatial resolutions at the center of the $100 \times 45 \times 2\text{ cm}^3$ prototype ($x = 50\text{ cm},\, y = 22.5\text{ cm}$) for successive algorithmic and optical optimizations.}
    \label{tab:res_upgrade}
    
   % \footnotesize
   % \newcolumntype{C}{>{\centering\arraybackslash}X}
    \begin{tabularx}{\textwidth
}{l c c C}
        \toprule
        \textbf{Configuration / Optimization Stage} & \textbf{Expected $\sigma_x$, cm} & \textbf{Expected $\sigma_y$, cm} & \textbf{Implementation Complexity} \\
        \midrule
        Baseline (air gap, 1D amplitude) & $\sim 4.7$ & $\sim 2.2$ & Minimal (prototype) \\
        + 2D MLE reconstruction (Equation~\eqref{eq:mle}) & $\sim 4.0$ & $\sim 1.9$ & Low (algorithm) \\
        + Specular reflectors (free ends) & $\sim 3.1\text{--}3.4$ & $\sim 1.5\text{--}1.6$ & Low (Mylar film) \\
        + Optical coupling gel ($+30\text{--}50\,\%$ light) & $\sim 2.5\text{--}2.8$ & $\sim 1.2\text{--}1.4$ & Moderate (assembly) \\
        + Charge-timing ($Q + T$) readout & $\sim 2.2\text{--}2.5$ & $\sim 1.1\text{--}1.3$ & High (8-ch digitizer) \\
        \bottomrule
    \end{tabularx}
    
\end{table}
%========================================================

These developments offer immediate utility for future muon, trigger, and veto subsystems at major accelerator complexes---including NICA, HL-LHC, CEPC, and FCC-ee---as well as for orbital instruments and ground-based astroparticle facilities. 
In particular, this architecture offers substantial cost and channel-reduction advantages for the outer muon and veto layers of the CEPC detector~\cite{CEPC_CDR_Vol2,CEPC_Muon_RD2024}: replacing fine strip segmentation across its $\sim 4780\text{ m}^2$ instrumented area with large-area modules read out via four peripheral SiPMs (reaching $\sigma \sim 1.5\text{--}2.5\text{ cm}$ after optical and $Q+T$ optimization) can reduce front-end electronics channel counts by nearly an order of magnitude while satisfying the $\sigma_{r\phi, z} \approx 1.5\text{--}2.0\text{ cm}$ track-matching requirement. Furthermore, such meter-scale scintillation counters remain directly applicable to solar physics and ``space weather'' monitoring as well as ultra-high-energy cosmic-ray shower studies within the ATHLET program and Tien Shan Mountain Station complexes~\cite{Chubenko2004_ATHLET,Britvich2006_ATHLET,Mukashev2022_TienShan,Shepetov2025_Hodoscope}.
%========================================================

%========================================================
\bigskip
%========================================================
\paragraph{Acknowledgments:} The authors gratefully acknowledge Dr.~N.~V.~Anfimov, DrSc.~A.~M.~Artikov, DrSc.~Yu.~I.~Davydov, and Prof.~A.~V.~Kulikov for their insightful remarks and constructive discussions regarding the problem formulation. We also extend our sincere appreciation to our colleagues at DLNP JINR for their valuable feedback and productive discussions concerning the measurement methodology.

\paragraph{Funding:} This work was supported within the framework of the JINR Topical Plan under the research theme ``Development of Advanced Detectors and Analysis Methods, Hadronic and Rare Lepton Processes'' as part of the project ``Development of the Physics Program and Detectors for Experiments at the CEPC'' (Theme Registration No.~02-2-1151-1-2025/2027).
%========================================================

%========================================================

\appendix
\section{Component Optical and Photosensitivity Data}
\label{app:specs}
%==========================================

%========================================================
% A.1 
%========================================================
\subsection{Fluorescence Spectra of Scintillator and Fiber Guides}
\label{app:fibers}
%========================================================

\begin{figure}[htb!]
    \centering
    \includegraphics[width=0.72\textwidth]{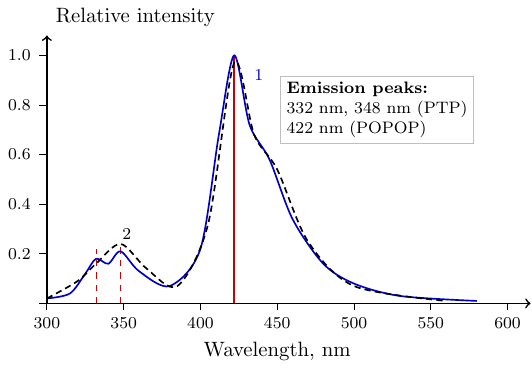}
    \caption{Fluorescence spectrum of a standard cylindrical scintillator ($D = 16\text{ mm}$, $L = 10\text{ mm}$; polystyrene $+ 1.5\,\%$ PTP $+ 0.015\,\%$ POPOP) under $280\text{ nm}$ excitation (Curve~1: standard emission profile; Curve~2: deuterated scintillator) \cite{Akimov2000}.}
    \label{fig:scint_spec}
\end{figure}

The fluorescence spectrum of a standard polystyrene-based scintillator (matching the baseline ATLAS TileCal formulation: polystyrene $\text{C}_8\text{H}_8 + 1.5\,\%$ PTP ($\text{C}_{18}\text{H}_{14}$) $+ 0.015\,\%$ POPOP ($\text{C}_{24}\text{H}_{16}\text{N}_2\text{O}_2$)) was thoroughly characterized in \cite{Akimov2000}. Under $280\text{ nm}$ optical excitation, the emission profile of a cylindrical specimen ($D = 16\text{ mm}$, $L = 10\text{ mm}$, Fig.~\ref{fig:scint_spec}) displays distinct luminescence peaks corresponding to the primary fluor PTP ($\lambda_{\max} \approx 348\text{ nm}$) and the secondary wavelength shifter POPOP ($\lambda_{\max} \approx 422\text{ nm}$).

%==============================================
% Fig 8:   
%==============================================
%========================================================

\begin{figure}[htb!]
    \centering
    \includegraphics[width=0.72\textwidth]{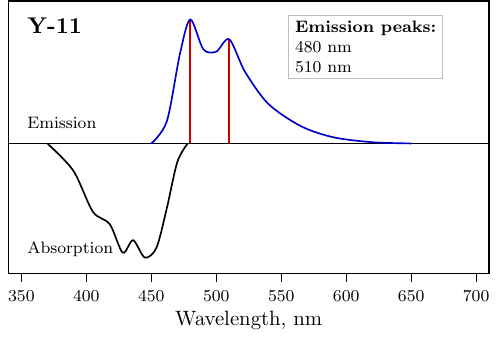}
    \caption{Optical absorption and fluorescence spectra of Kuraray Y-11 wavelength-shifting fiber \cite{Kuraray1999}.}
    \label{fig:y11_spec}
\end{figure}

In traditional readout architectures employing Kuraray Y-11 wavelength-shifting (WLS) fibers ($200\text{ ppm}$ dopant concentration, $1.0\text{ mm}$ diameter), the primary light is re-emitted at longer wavelengths, producing characteristic peaks at $\lambda = 480\text{ nm}$ and $\lambda = 510\text{ nm}$ (Fig.~\ref{fig:y11_spec}).

%==============================================
% Fig 9
%==============================================
%========================================================

Conversely, when light is extracted directly through high-purity transparent PMMA optical fibers such as Raytela PGR-FB1000 (T9L18AH07, Toray Industries Inc.), the original emission spectrum is transmitted without wavelength shifting, while the effective attenuation length extends from $\lambda_{\text{att}} \approx 288\text{ cm}$ (typical for Y-11(200ppm)MS) 
%\cite{Shalyugin2026,ATL-TILE-TR-053}
\cite{Shalyugin2026,Kuraray1999,ATL-TILE-TR-053} 
to tens of meters ($\lambda_{\text{att}} \approx 22\text{ m}$, corresponding to a typical attenuation of $200\text{ dB/km}$, as compared with the effective attenuation length $\lambda_{\text{att}} \approx 12\text{ cm}$ of injection-molded scintillator tiles \cite{Stanek1994}).
%========================================================

%========================================================
% A.2
%========================================================
\subsection{Photodetector Spectral Sensitivity Comparison}
%========================================================

\begin{figure}[htb!]
    \centering
    \begin{minipage}[b]{0.485\textwidth}
        \centering
        \includegraphics[width=\textwidth]{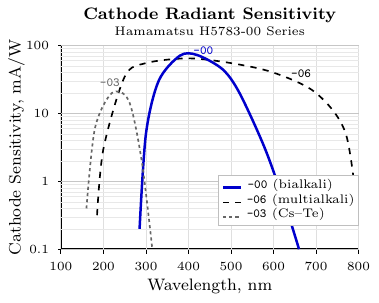}
        \par\vspace{4pt}
        (\textbf{a}) Typical photocathode radiant sensitivity.
    \end{minipage}
    \hfill
    \begin{minipage}[b]{0.485\textwidth}
        \centering
        \includegraphics[width=\textwidth]{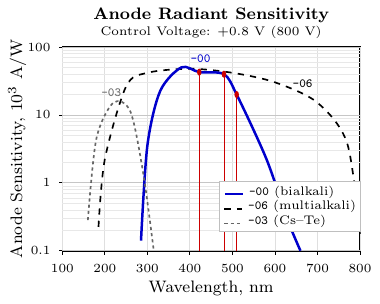}
        \par\vspace{4pt}
        (\textbf{b}) Typical anode radiant sensitivity.
    \end{minipage}
    \caption{Spectral response curves of the Hamamatsu H5783-00 PMT module (left: photocathode sensitivity in $\text{mA/W}$; right: anode sensitivity in $10^{-6}\text{ A/nW} = 10^3\text{ A/W}$ at $+0.8\text{ V}$ control voltage, with red markers indicating the $422$, $480$, and $510\text{ nm}$ lines from Table~\ref{tab:sens_comp}) \cite{Hamamatsu_H5783}.}
    \label{fig:pmt_spec}
\end{figure}

\begin{figure}[htb!]
    \centering
    \begin{minipage}[b]{0.485\textwidth}
        \centering
        \includegraphics[width=\textwidth]{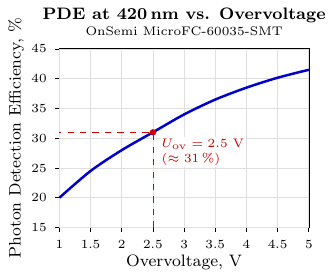}
        \par\vspace{4pt}
        (\textbf{a}) Photon detection efficiency versus bias overvoltage.
    \end{minipage}
    \hfill
    \begin{minipage}[b]{0.485\textwidth}
        \centering
        \includegraphics[width=\textwidth]{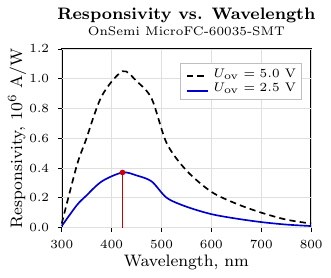}
        \par\vspace{4pt}
        (\textbf{b}) Spectral responsivity versus wavelength.
    \end{minipage}
    \caption{Operational and spectral performance of OnSemi's MicroFC-60035-SMT SiPM (representative of the MicroFC series) \cite{OnSemi_SiPM}.}
    \label{fig:sipm_spec}
\end{figure}

To benchmark sensor performance, we compare the compact, magnetic-field-resistant Hamamatsu H5783-00
%To benchmark sensor performance, we compare the compact and resistant to magnetic fields Hamamatsu H5783-00  
(type \texttt{-00} bialkali photocathode) PMT module with an integrated high-voltage converter (built around the R5600 tube with a $10\text{ mm}$ photocathode diameter) against the OnSemi MicroFC-60035-SMT silicon photomultiplier ($6 \times 6\text{ mm}^2$ active area). For the H5783-00 assembly, Fig.~\ref{fig:pmt_spec}\,\textit{(a)} illustrates the typical photocathode radiant sensitivity, whereas Fig.~\ref{fig:pmt_spec}\,\textit{(b)} shows the anode spectral sensitivity curve at the nominal R5600 operating voltage ($800\text{ V}$). The operational and spectral characteristics of the SiPM are depicted in Fig.~\ref{fig:sipm_spec}: panel~\textit{(a)} plots the photon detection efficiency (PDE) as a function of bias overvoltage, and panel~\textit{(b)} displays the spectral responsivity across the sensitive wavelength range.

%==============================================
% Fig 10
%==============================================
%==============================================

%==============================================
% Fig 11
%==============================================
%==============================================

For quantitative comparison, catalog anode sensitivity figures for the PMT (measured at a $0.8\text{ V}$ control voltage, corresponding to an $800\text{ V}$ supply, using the conversion $10^{-6}\text{ A/nW} = 10^{3}\text{ A/W}$) and the MicroFC-60035-SMT SiPM (at an operating bias of $U_{\text{op}} = 24.5 + 2.5 = 27.0\text{ V}$) are compiled in Table~\ref{tab:sens_comp}.

%========================================================
% Table 5
%========================================================
\begin{table}[htb!]
    \caption{Anode radiant sensitivity comparison between the discontinued Hamamatsu H5783-00 PMT (CDF~II veto baseline, at $800\text{ V}$) and OnSemi's MicroFC-60035-SMT SiPM (at $27.0\text{ V}$) at the effective emission wavelengths of the optical readout chain. Primary UV luminescence from the PTP activator ($\lambda \approx 348\text{ nm}$) is re-absorbed locally within the bulk scintillator and shifted to the $422\text{ nm}$ POPOP band.}
    \label{tab:sens_comp}
    \begin{tabularx}{\textwidth}{@{}l@{~}C@{~}C@{~}C@{~}C@{}}
        \toprule
        \textbf{Spectral Line (Emission Source)} & \textbf{Wavelength $\lambda$, nm} & \textbf{H5783-00 PMT, $10^4\text{ A/W}$} & \textbf{MicroFC SiPM, $10^5\text{ A/W}$} & \textbf{Anode Gain, SiPM / PMT} \\
        \midrule
        POPOP shifter (scint.) & 422 & 4.3 & 3.7 & $\times 8.6$ \\
        Y-11 WLS fiber (peak 1) & 480 & 4.0 & 3.1 & $\times 7.7$ \\
        Y-11 WLS fiber (peak 2) & 510 & 2.0 & 2.0 & $\times 10.0$ \\
        \bottomrule
    \end{tabularx}
\end{table}
%========================================================

\textbf{Optical chain optimization takeaway:} In a full-scale scintillator plate, primary UV photons from the PTP activator ($\lambda \approx 348\text{ nm}$, observed only in small-sample surface luminescence spectra) are absorbed locally within the bulk medium and re-emitted by the POPOP shifter around $\lambda \approx 420\text{--}422\text{ nm}$. Consequently, practical light collection operates exclusively in the blue POPOP band ($\sim 422\text{ nm}$, Configuration~B with clear PMMA fibers) or in the green WLS emission band ($\sim 480\text{--}510\text{ nm}$, Configuration~A with WLS strips). 

As shown in Table~\ref{tab:sens_comp}, replacing the legacy CDF~II baseline readout (Y-11 WLS fiber coupled to the discontinued Hamamatsu H5783-00 PMT) with MicroFC-60035-SMT SiPMs yields a $7.7\text{--}10.0$-fold gain in anode radiant sensitivity in the green WLS band ($480\text{--}510\text{ nm}$) and an $8.6$-fold gain at the primary POPOP peak ($422\text{ nm}$). It should be noted that while modern Hamamatsu PMT assemblies equipped with super-bialkali (SBA) or ultra-bialkali (UBA) photocathodes achieve photon quantum efficiencies ($\text{QE} \approx 25\text{--}35\,\%$ in the $420\text{--}500\text{ nm}$ band) comparable to the $\text{PDE}$ of modern SiPMs, solid-state SiPMs retain decisive practical advantages for large-area collider and astroparticle systems: complete immunity to strong magnetic fields, low bias voltage ($\sim 27\text{ V}$ vs.\ $800\text{--}1000\text{ V}$), compact millimeter-scale packaging, and substantially lower per-channel cost.
%========================================================

%========================================================

%========================================================
\end{document}